\documentclass[%
 reprint,
 superscriptaddress,
 amsmath,amssymb,
 aps,
 prb,
]{revtex4-2}

\usepackage{graphicx}
\usepackage{dcolumn}
\usepackage{bm}
\usepackage{placeins}
\usepackage{gensymb}
\usepackage{orcidlink}

\renewcommand{\Vec}[1]{\mathbf{#1}}
\renewcommand{\d}{\mathrm{d}}

\begin{document}

\preprint{APS/123-QED}

\title{Plasma phase diagram of Laughlin states in moir\'e ideal Chern bands}

\author{Tom-Lukas Lübbeke\,\orcidlink{0009-0004-9995-4193}}
 \email{tomluebb@stanford.edu}
 \affiliation{%
 Department of Physics, Stanford University, Stanford, CA 94305, USA
 }%
 \affiliation{Institut für Theoretische Physik, Universität Leipzig, Brüderstraße 16, 04103, Leipzig, Germany}%
\author{Trithep Devakul}%
 \email{tdevakul@stanford.edu}
\affiliation{%
 Department of Physics, Stanford University, Stanford, CA 94305, USA
}%

\date{\today}

\begin{abstract}
We study generalized Laughlin states in moir\'e ideal Chern bands through their mapping to a classical one-component plasma in a periodic background potential. 
Using Monte Carlo simulations, we determine the phase diagram of this plasma for the ideal Chern band of chiral twisted bilayer graphene and for a strongly pinned lattice Coulomb gas limit. 
We find transitions from a conducting plasma to ordered dielectric phases. These are first order or BKT transitions depending on filling.
For all fillings relevant to the experimentally observed fractional Chern insulators, the physical Laughlin states lie robustly in the plasma phase, and thus represent incompressible fractional quantum Hall fluids.
\end{abstract}

\maketitle

\section{\label{sec:intro}Introduction}

The celebrated Laughlin wavefunction~\cite{Laughlin1983}
\begin{equation}
    \psi(\Vec{r}_1,...,\Vec{r}_{N})=\prod_{i<j}(z_i-z_j)^m\prod_{i=1}^{N}e^{-\frac{1}{4}B|\Vec{r}_i|^2}
    \label{eq:laughlin}
\end{equation}
with $z_i = x_i+iy_i$ and $\hbar=e=1$ captures the universal physics of the fractional quantum Hall effect at filling factor $\nu=1/m$ ($m$ an odd integer) of the lowest Landau level in a uniform magnetic field $B$.
It is the exact ground state of electrons in the lowest Landau level for a family of model repulsive interactions~\cite{exact_groundstate_Haldane_1983,exact_groundstate_Trugman_Kivelson_1985} and a good approximation of the true ground state for realistic interactions.

However, the Laughlin state ceases to describe a fractional quantum Hall state at extremely low densities, $\nu\lesssim 1/70$, where Eq~\eqref{eq:laughlin} no longer describes a uniform fluid and instead describes a crystalline state of electrons. 
This crystallization is an intrinsic property of Eq~\eqref{eq:laughlin},  best seen through the plasma analogy, in which the amplitude of the wavefunction is interpreted as the Boltzmann weight of a system of classical particles
\begin{align}
    |\psi(\Vec{r}_1,...,\Vec{r}_N)|^2 &\propto\exp[-\beta_{\text{eff}} U_{\text{OCP}}(\Vec{r}_1,...,\Vec{r}_N)],\notag\\
    U_{\text{OCP}}(\Vec{r}_1,...,\Vec{r}_N)&=\sum_{i<j}-\ln|\Vec{r}_i-\Vec{r}_j| + \frac{B}{4m}\sum_{i=1}^N{|\Vec{r}_i|^2}.
\end{align}
The particles are taken to have positive charge $+1$, with logarithmic (2D Coulomb) interactions in a uniform negative charge background, known as the one-component plasma (OCP).
All density-density correlation functions of the Laughlin state are therefore equivalent to those of the OCP at an effective temperature $T_{\text{eff}}=1/\beta_{\text{eff}}=1/(2m)$.
The OCP is known to freeze into a solid below $T_{\text{eff}}\lesssim 1/140$ \cite{Caillol1982}, and therefore the Laughlin state also describes a quasi-long-range-ordered crystal for $m\gtrsim 70$.
This transition is typically regarded as irrelevant to the real FQH effect, since the Laughlin state is no longer a good approximation to the true ground state of a 2D electron gas with realistic interactions at such low densities.
However, it was recently pointed out by Moitra and Sodemann~\cite{moitra2025} that this intrinsic crystallization of the Laughlin state can potentially be physically relevant in so-called ``ideal Chern bands'' or ``Aharonov-Casher bands'' (AC bands).

As first shown by Aharonov and Casher~\cite{AC1979}, a Dirac electron in a spatially inhomogeneous periodic magnetic field $B(\Vec{r})$ also exhibits an exact zero-energy band with analytic similarities to the lowest Landau level.
Similar Chern bands are also realized at zero magnetic field in certain idealized limits of moir\'e materials~\cite{Tarnopolsky2019,Ledwith2020,wang2021exact,ledwith2023vortexability}, such as the chiral limit of twisted bilayer graphene~\cite{Tarnopolsky2019} (TBG). Similar limits have also been discovered in twisted transition metal dichalcogenides~\cite{crepel2024chiral,shi2024adiabatic} and rhombohedral multilayer graphene on hBN~\cite{tan2025ideal,may-mannSkyrmionFractionalChern2026}.
The analytic similarity of ideal Chern bands to that of the lowest Landau level~\cite{icb_ll_Roy_2014,icb_ll_Claassen_Lee_Thomale_Qi_Devereaux_2015,icb_ll_Jackson_Möller_Roy_2015,icb_ll_Mera_Ozawa_2021,wang2021exact,icb_ll_Dong_Wang_Ledwith_Vishwanath_Parker_2023,icb_ll_Estienne_Regnault_Crépel_2023} allows the construction of generalized Laughlin wavefunctions (reviewed shortly), which describe idealized limits of fractional Chern insulator phases~\cite{fci_regnaultFractionalChernInsulator2011,fci_shengFractionalQuantumHall2011,fci_sunNearlyFlatbandsNontrivial2011,fci_tangHighTemperatureFractionalQuantum2011,fci_wuZoologyFractionalChern2012,fqah_juFractionalQuantumAnomalous2024,fqah_morales-duranFractionalizedElectronsMoire2024} that have been observed in moir\'e bilayer graphene~\cite{Spanton2018-FCI-TBG-1,Xie2021-FCI-TBG-2} and at zero magnetic field in twisted bilayer MoTe$_2$~\cite{Cai2023-fqah-TMD-1,Zeng2023-fqah-TMD-2,Park2023-fqah-TMD-3,Xu2023-fqah-TMD-4,exp_mote2_kangEvidenceFractionalQuantum2024,exp_mote2_kangTimereversalSymmetryBreaking2025,exp_mote2_parkFerromagnetismTopologyHigher2025,exp_mote2_wangHiddenStatesDynamics2025} and rhombohedral graphene~\cite{Lu2024-fqah-RMG-1,exp_rmg_choiSuperconductivityQuantizedAnomalous2025,Lu2025-fqah-RMG-2}.

Ref~\cite{moitra2025} considered the case of a Dirac electron in a periodic magnetic field $\Vec{B}(\Vec{r})=B(\Vec{r})\Vec{e}_z$, such that $\Vec{B}(\Vec{r})$ carries $m$ magnetic flux quanta per unit cell (and hence there is $1$ electron per unit cell at $\nu=1/m$).
Dirac electrons in spatially inhomogeneous magnetic fields exhibit a zero energy band with wave functions given by~\cite{AC1979}
\begin{equation}\label{eq:AC-wavefunction}
    \psi(\Vec{r})=f(z)e^{-\phi(\Vec{r})}
\end{equation}
in Coulomb gauge, where $f(z)$ is an entire function of $z$ and $\phi(\Vec{r})$ is a real function satisfying $\nabla^2\phi(\Vec{r})=B(\Vec{r})$. 
We will generally refer to flat bands with states of this form as AC bands. 
Since all states share the common factor $e^{-\phi(\Vec{r})}$,
this gives rise to the generalized Laughlin wave functions 
\begin{equation}
    \psi(\Vec{r}_1,...,\Vec{r}_N)=\prod_{i<j}(z_i-z_j)^m\prod_{i=1}^Ne^{-\phi(\Vec{r}_i)}
\end{equation}
and a plasma analogy
\begin{align}\label{eq:plasma_AC}
    |\psi(\Vec{r}_1,...,\Vec{r}_N)|^2\propto\exp\left[-\beta_{\rm eff} U(\Vec{r}_1,...,\Vec{r}_N)\right],\notag\\
    U(\Vec{r}_1,...,\Vec{r}_N)=\sum_{i<j}-\ln|\Vec{r}_i-\Vec{r}_j| + \sum_{i=1}^N\frac{1}{m}\phi(\Vec{r}_i).
\end{align}
This corresponds to an OCP of particles with charge $q=+1$ in the presence of an inhomogeneous background potential $\frac{1}{m}\phi(\Vec{r})$, which can be interpreted as arising from an inhomogeneous charge background $\rho(\Vec{r})=-B(\Vec{r})/(2\pi m)$.  
The non-uniform $B(\Vec{r})$ adds an additional length scale into the problem.

In the situation considered in Ref~\cite{moitra2025} the background charge is an array of negatively charged ions, each of charge $-1$. 
In this case, the OCP exhibits a BKT transition at low temperatures to a ``dielectric'' phase~\cite{Choquard1989} in which each electron becomes tightly bound to its ion, with only small fluctuations about these positions.
This BKT transition can occur at much higher temperatures (and hence higher $\nu$) than the freezing transition of the uniform OCP.
It was pointed out in Ref~\cite{moitra2025} that even the $\nu=1/3$ Laughlin state can correspond to the OCP in the dielectric phase in this model.
The resulting state appears to be quite exotic: it is gapless with continuously-varying power-law correlations and irrational charged quasiparticles. 

\begin{figure}
    \centering
    \includegraphics{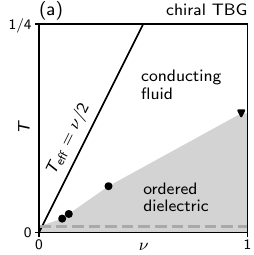}%
    \includegraphics{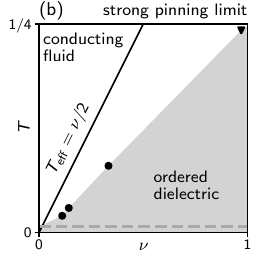}%
    \caption{Temperature versus filling fraction phase diagram of the OCP in two periodic potentials. The black line shows the effective temperatures of the plasma analogous to the Laughlin state at the respective filling \(T_{\rm eff}=\nu/2\). The black markers show the determined critical points with different characteristics: circles mark first order transitions and triangles mark BKT transitions. The phase boundaries merely interpolate the determined critical points; we expect the actual phase boundaries to be at lower temperatures and show more features for incommensurate fillings. The dashed line shows the transition temperature of the OCP in a uniform background $T=1/140$ for comparison. \textbf{(a):} Phase diagram of the OCP in the background potential from the plasma analogy of the Laughlin state in chiral TBG. \textbf{(b):} Phase diagram of the OCP in the limit of a strongly pinning background potential.}
    \label{fig:summary}
\end{figure}

In this work, we address the question of whether this physics could be relevant to the AC bands realized in idealized limits of moir\'e materials. The key difference is that the moir\'e Chern bands always have $1$ magnetic flux quantum per moir\'e unit cell, and correspondingly $1/m$ electrons per moir\'e unit cell at $\nu=1/m$. 
In the plasma analogy of idealized moir\'e materials, the inhomogeneous background potential describes the potential arising from a periodic array of ions of charge $-1/m$ per unit cell.
In this situation, the low-temperature dielectric phase is a ``pinned crystal'' that further breaks discrete translation symmetry (e.g., to a $\sqrt{3}\times\sqrt{3}$ enlarged unit cell for $m=3$). 
The question is whether the transition temperature of this OCP could be sufficiently high such that the dielectric phase could be realized in Laughlin states at realistic fillings of, say, $\nu=1/3$ or $\nu=1/5$.
To address this question, we use Metropolis-Hastings Monte Carlo methods~\cite{metropolis_hastings_Metropolis_Rosenbluth_Rosenbluth_Teller_Teller_1953,metropolis_hastings_Hastings_1970} which have been widely applied to study the fractional quantum Hall effect~\cite{Laughlin1983,fqh_mcmc_Morf_Halperin_1986,fqh_mcmc_Tserkovnyak_Simon_2003,fqh_mcmc_Baraban_Zikos_Bonesteel_Simon_2009,fqh_mcmc_Ciftja_Cornelius_Brown_Taylor_2011,fqh_mcmc_Wang_Geraedts_Rezayi_Haldane_2019,fqh_mcmc_Wang_Quang_Trung_Xu_Long_Yang_Yang_Meng_2026,agreeing_Iyer_Mora_Guerci_2026}.

The main result of this work is that these Laughlin states all lie clearly on the plasma side of the phase diagram (as summarized in the phase diagrams in Fig~\ref{fig:summary}).
We first map out the classical phase diagram for the plasma analogy of the Laughlin state in the chiral limit of TBG, and determine the nature of its phase transitions.  
The classical phase diagram is spanned by two dimensionless parameters: the number of electrons per moir\'e unit cell ($\nu$), and the temperature ($T$) of the plasma. 
The Laughlin state corresponds to the line $T_{\text{eff}}(\nu)=\nu/2$ through this phase diagram.  
Fig~\ref{fig:summary}a shows the critical temperature for the transition to the ordered dielectric, $T_c(\nu)$, which remains below $T_{\text{eff}}$ for all physically relevant $\nu$ and only becomes relevant at filling factors comparable to that of the uniform case.
We further demonstrate that this is likely the case for all moir\'e ideal Chern bands, not just chiral TBG. 
Specifically, we show in Fig~\ref{fig:summary}b that the same result applies even in the limit in which $\phi(\Vec{r})$ is maximally inhomogeneous, which should maximally favor the dielectric phase.

\section{Chiral TBG}\label{sec:chiral-tbg}

We first consider the chiral limit of twisted bilayer graphene (TBG), as a specific model which hosts AC bands of the form in Eq~\eqref{eq:AC-wavefunction}. 
In this section, we review the model and describe our methods for determining the classical phase diagram of the plasma analogy of its generalized Laughlin states.

\subsection{Model}

\begin{figure}
    \centering
    \includegraphics{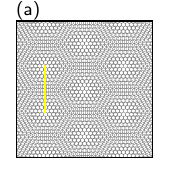}%
    \includegraphics{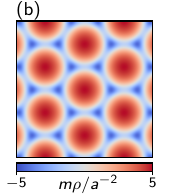}%
    \includegraphics{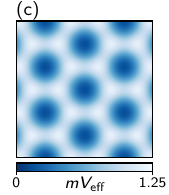}
    \includegraphics{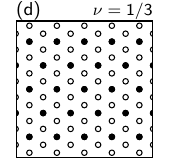}%
    \includegraphics{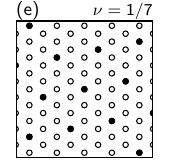}%
    \includegraphics{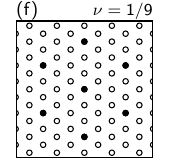}
    \caption{Representation of the AC band and plasma analogy of chiral TBG. \textbf{(a):} real space structure of twisted bilayer graphene (TBG) with two hexagonal lattices twisted relative to each other (here by \(5\degree\) for visibility) resulting in a triangular lattice with longer periodicity. The moiré lattice translation $|\Vec{a}_1|=a$ is shown in yellow. \textbf{(b):} The effective background charge in the plasma analogy of chiral TBG with a total charge of $-1/m$ per moir\'e unit cell, and \textbf{(c):} the effective background potential of the plasma analogy of chiral TBG. \textbf{(d)-(f):} Symmetry broken Wigner crystal-like configurations of particles in a triangular lattice for commensurate filling fractions. Empty circles represent unoccupied minima of the background potential and black dots represent occupied minima.}
    \label{fig:representation}
\end{figure}

Our starting point is the Bistritzer-MacDonald continuum model for TBG~\cite{BM_hamiltonian} in the chiral limit~\cite{Tarnopolsky2019}.
 The Hamiltonian takes the form
\begin{align}
    \langle\Vec{k}|H_{BM}|\Vec{k}'\rangle&=\begin{pmatrix}
        0 & D_{\Vec{k}\Vec{k}'}\\D_{\Vec{k}'\Vec{k}}^\dagger & 0
    \end{pmatrix}\notag\\
    D_{\Vec{k}\Vec{k}'}&=\begin{pmatrix}
        v_F(k-K^1)\delta_{\Vec{k}\Vec{k}'} & w_{AB}U_{\Vec{k}\Vec{k}'}\\w_{AB}U_{\Vec{k}'\Vec{k}} & v_F(k-K^2)\delta_{\Vec{k}\Vec{k}'}
    \end{pmatrix}\label{eq:BM-Hamiltonian}\\
    U_{\Vec{k}\Vec{k}'}&=\delta_{\Vec{k}-\Vec{k}',\Vec{0}}+\omega\delta_{\Vec{k}-\Vec{k}',\Vec{b}_1+\Vec{b}_2}+\omega^*\delta_{\Vec{k}-\Vec{k}',\Vec{b}_2}.\notag
\end{align}
Here the non-bold letters are the complex versions of the respective boldface vectors: $\Vec{k}=(k_1\ k_2)^T$, $k=k_1+ik_2$. \(\Vec{K}^1=k_D\sin\frac{\theta}{2}\left(-\sqrt{3}\ 1\right)^T\) and \(\Vec{K}^2=k_D\sin\frac{\theta}{2}\left(-\sqrt{3}\ -1\right)^T\) are the Dirac \(K\) points of the two rotated layers (which become the \(K\) and \(K'\) points of the moiré Brillouin zone), and have a distance \(|\Vec{K}^1-\Vec{K}^2|=k_\theta=2k_D\sin\frac{\theta}{2}\) with the single layer Dirac momentum \(k_D\). \(\Vec{b}_1=\sqrt{3}k_\theta(1\ 0)^T\) and \(\Vec{b}_2=\sqrt{3}k_\theta(-1/2\ \sqrt{3}/2)^T\) are the reciprocal lattice vectors of the moiré Brillouin zone whose dual vectors \(\Vec{a}_1\) and \(\Vec{a}_2\) span the triangular moiré lattice with \(|\Vec{a}_1|=|\Vec{a}_2|\equiv a\) and \(\Vec{a}_1\times\Vec{a}_2=\sqrt{3}a^2/2\equiv A_{\rm uc}\). \(w_{AB}\) is the tunnelling amplitude between A and B sublattices of the two layers, \(v_F\) is the bare Fermi velocity and $\omega=e^{i2\pi/3}$. For this model, only states close to the single layer \(K\) points are considered and spin degeneracy is neglected. Thus, the states in this model are four component spinors where the components correspond to the layer \(l=1,2\) and sublattice \(\sigma=A,B\) degrees of freedom. 
Here, we organise the spinor as \(\psi_{l,\sigma}(\Vec{r})=(\psi_{1,A}(\Vec{r}),\psi_{2,A}(\Vec{r}),\psi_{1,B}(\Vec{r}),\psi_{2,B}(\Vec{r}))_{l,\sigma}\) for the chiral symmetry to be directly visible. For this chiral limit, the hopping between equal sublattices is set to zero \(w_{AA}=0\), which would otherwise introduce non-zero terms in the diagonal blocks. Up to units, the Hamiltonian only depends on the dimensionless parameter \(\alpha=w_{AB}/v_Fk_\theta\).

At certain magic angles (with the first one for \(\alpha\approx0.586\)) an exactly flat B sublattice polarised zero energy band can be found. Its Bloch states
can be expressed in terms of the holomorphic theta function of rational characteristics (see e.g.~\cite{Mumford1983})
\begin{equation}
    \vartheta_{a,b}(z|\tau)=\sum_{n=-\infty}^\infty e^{i\pi\tau (n+a)^2+i2\pi (n+a)(z+b)}
\end{equation}
as
\begin{equation}
    \psi^\Vec{k}_{l,\sigma}(\Vec{r})=\frac{\vartheta_{\frac{\Vec{k}\cdot\Vec{a}_1}{2\pi}-\frac{1}{2},-\frac{\Vec{k}\cdot\Vec{a}_2}{2\pi}-\frac{1}{2}}(z/a_1|\omega)}{\vartheta_{-\frac{1}{2},-\frac{1}{2}}(z/a_1|\omega)}\psi^\Vec{0}_{l,\sigma}(\Vec{r}) 
\end{equation}
where $\psi^{\Vec{0}}_{l,\sigma}(\Vec{r})$ is the $B$ polarized eigenstate of $H_{BM}$ at Bloch momentum $\Vec{k}=\Vec{0}$~\cite{Tarnopolsky2019} (which we obtain by diagonalizing the $H_{BM}$ at the first magic angle with a small constant sublattice potential to lift the degeneracy).
Henceforth, we restrict ourselves to this sublattice polarised band and thus drop the sublattice index. Note that $\psi^\Vec{k}$ is non-singular as the zeros of the theta function in the denominator coincide with points where the entire spinor $\psi^\Vec{0}$ vanishes at $\Vec{r}=(0,0)$ (note this differs from the position of this zero in Ref~\cite{Tarnopolsky2019} due to a different choice of coordinate system). 

Since the magnetic Bloch states of the lowest Landau level can be written as 
\begin{equation}
\psi^\Vec{k}_{\rm LLL}(\Vec{r})=\vartheta_{\frac{\Vec{k}\cdot\Vec{a}_1}{2\pi},-\frac{\Vec{k}\cdot\Vec{a}_2}{2\pi}}(z/a_1|\omega)e^{-\frac{\pi y^2}{A_{\rm uc}}},
\end{equation}
we have that
\begin{align}
    \psi^\Vec{k}_{l}(\Vec{r})&=\psi_{\text{LLL}}^{\Vec{k}-\frac{1}{2}(\Vec{b}_1+\Vec{b}_2)}
    \frac{e^{\pi y^2/A_{\rm uc}}\psi^\Vec{0}_{l}(\Vec{r})}{\vartheta_{-\frac{1}{2},-\frac{1}{2}}(z/a_1|\omega)} \notag\\
    &\equiv\psi_{\text{LLL}}^{\Vec{k}-\frac{1}{2}(\Vec{b}_1+\Vec{b}_2)}(\Vec{r}) \chi_{l}(\Vec{r}).
\end{align}
Here, the moir\'e unit cell, spanned by $\Vec{a}_1$ and $\Vec{a}_2$, corresponds to the magnetic unit cell of the associated Landau level which contains one flux quantum. This fixes the Landau level filling to equal the lattice filling of electrons and distinguishes the moir\'e ideal Chern bands that we consider from the AC bands considered in Ref~\cite{moitra2025}, which have more than one flux quantum per unit cell.

Since all states share the same $\chi_l(\Vec{r})$ factor, this allows us to write down the generalized Laughlin wavefunction which, on the disc geometry, takes the form 
\begin{equation}
    \psi(\Vec{r}_1,l_1,...,\Vec{r}_N,l_N)=\prod_{i<j}(z_i-z_j)^m\prod_{i=1}^N\left[e^{-\frac{\pi|\Vec{r}_i|^2}{2A_{\rm uc}}}\chi_{l_i}(\Vec{r}_i)\right].
\end{equation}

The electron density of this Laughlin state, summed over layer indices, is again analogous to the Boltzmann weight of the one component plasma (OCP) in an external potential \cite{Laughlin1983}
\begin{align}
    \sum_{l_1,...,l_N=1}^2|\psi(\Vec{r}_1,l_1,...,\Vec{r}_N,l_N)|^2&\propto\exp\left[-\beta U(\Vec{r}_1,...,\Vec{r}_N)\right]
\end{align}
with
\begin{align}
    U(\Vec{r}_1,...,\Vec{r}_N)&=\sum_{i<j}-\ln|\Vec{r}_i-\Vec{r}_j| \notag\\
    &+ \sum_{i=1}^N\left(\frac{\pi|\Vec{r}_i|^2}{2mA_{\rm uc}}-\frac{1}{2m}\ln\left(\sum_{l=1}^2\left|\chi_l(\Vec{r}_i)\right|^2\right)\right)\label{eq:boltzmann_weight}
\end{align}
with an effective inverse temperature \(\beta=2m\) and particle charge \(q=+1\). Due to this analogy, the density-density correlations of this Laughlin state can be understood from studying the correlations of the OCP with an additional periodic potential $V(\Vec{r})=-\frac{1}{2m}\ln \sum_{l} |\chi_l(\Vec{r})|^2$.

The potential is generated by a periodic charge background with a total charge of $-1/m$ per moir\'e unit cell which is cancelled when the charged particles have an average filling of \(\nu=1/m\) of the moir\'e unit cells. 
This effective charge distribution is shown in Fig~\ref{fig:representation}b for $m=1$ as well as the periodic part of the potential in Fig~\ref{fig:representation}c. 

At high temperatures, we expect the system to be a hot plasma with perfect screening, i.e. we expect the inverse static dielectric constant \(\epsilon^{-1}\to0\) in the thermodynamic limit. 
At low temperatures, we expect that the particles become bound to minima of the background potential (that is, bound to where the negative background charge distribution is concentrated) and support polarization in response to a test charge, i.e. \(\epsilon^{-1}>0\) in the thermodynamic limit.

The inverse dielectric constant can be computed as \cite{moitra2025}
\begin{equation}\label{eq:eps_inv}
    \epsilon^{-1}=1-2\pi\beta\lim_{\Vec{q}\to\Vec{0}}\frac{S(\Vec{q})}{|\Vec{q}|^2}
\end{equation}
with the static structure factor
\begin{equation}
    S(\Vec{q})=\frac{1}{A_{\rm sys}}\left(\left\langle\left|\sum_ie^{-i\Vec{q}\cdot\Vec{r}_i}\right|^2\right\rangle-\left|\left\langle\sum_ie^{-i\Vec{q}\cdot\Vec{r}_i}\right\rangle\right|^2\right).
\end{equation}

In particular, we focus on commensurate filling fractions \(\nu\) for which the triangular Wigner-like crystal at low temperatures is commensurate with the periodic external potential.
For such fillings the charged particles will arrange in such a Wigner-like crystal at low temperatures, as this simultaneously minimizes the external potential and the interactions. These configurations are shown in Fig~\ref{fig:representation} (d)-(f) for $\nu=1/3, 1/7,$ and $1/9$.

As an order parameter for this transition we consider the intensity of the Bragg peaks in the structure factor at momenta $\Vec{q}_\ast$ corresponding to the resulting ordered crystal
\begin{equation}\label{eq:m}
    m^2(\Vec{q}_\ast)=\left\langle\left|\frac{1}{N}\sum_ie^{-i\Vec{q}_\ast\cdot\Vec{r}_i}\right|^2\right\rangle.
\end{equation}

Note that a priori, the transition from the conducting fluid to a dielectric and the transition from a disordered state to a long range ordered crystal do not have to occur simultaneously. If these do not occur at the same temperature this could lead to interesting intermediate phases~\cite{Halperin1979}.

\subsection{Results}

\begin{figure}
    \centering
    \includegraphics[width=\linewidth,trim={0.2cm 0 0.2cm 0},clip]{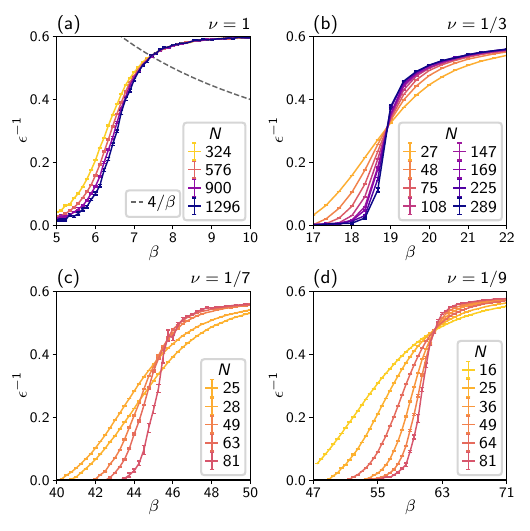}
    \caption{\(\epsilon^{-1}\) of charged particles in the background potential from the plasma analogy of chiral TBG depending on temperature and system size for different moiré cell fillings \(\nu\).}
    \label{fig:eps_inv_tbg}
\end{figure}

We simulate canonical ensembles of systems of \(N\) charged particles with classical Markov chain Monte Carlo techniques. 
These experience the background potential coming from the plasma analogy of the Laughlin state in chiral TBG \eqref{eq:boltzmann_weight} which is periodic in the triangular moiré lattice. 
The systems are placed in periodic boundaries with \(N_{\rm uc}\) unit cells that are commensurate with the moir\'e lattice. We investigate the fillings \(\nu=N/N_{\rm uc}=1,1/3,1/7,1/9\) which are the first commensurate filling fractions of a triangular crystal (see structures in Fig~\ref{fig:representation}).
From the ensemble we calculate the inverse dielectric constant in Fig~\ref{fig:eps_inv_tbg} and the order parameter in Fig~\ref{fig:m_tbg}. 
See appendix~\ref{app:simulations} for more details on the simulations.

\begin{figure}
    \centering
    \includegraphics[width=\linewidth,trim={0.2cm 0 0.2cm 0},clip]{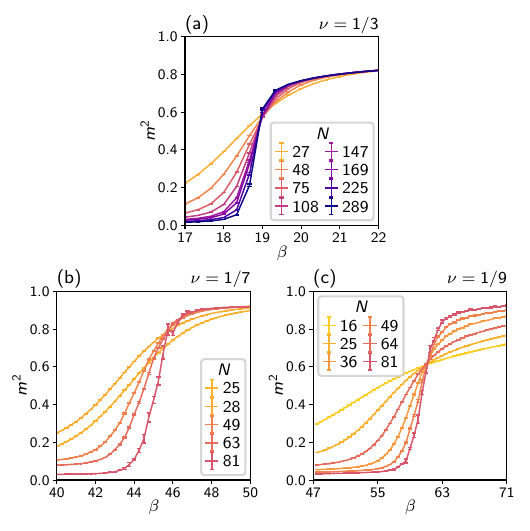}
    \caption{Order parameter \(m^2\) of charged particles in the background potential from the plasma analogy of chiral TBG depending on temperature and system size for different moiré unit cell fillings \(\nu\). }
    \label{fig:m_tbg}
\end{figure}

All filling fractions feature clear phase transitions in both $\epsilon^{-1}$ and $m^2$. For all fillings, we find critical $\beta$ values that are much smaller than $\beta=140$ where the uniform OCP stops being a plasma. So indeed, the inhomogeneous effective charge background greatly enhances the critical temperature of the dielectric phase. Still, we find that the critical $\beta$ values are significantly higher than those corresponding to the physical Laughlin state \(\beta_{\text{eff}}=2m\). 
Thus, the Laughlin states describe incompressible quantum Hall fluids at these fillings in chiral TBG. 

We further investigate the properties of these classical phase transitions. 
For \(\nu=1\) our results are consistent with the expected BKT transition, for which the dielectric constant has a universal jump at the critical temperature from \(\epsilon^{-1}=0\) in the plasma phase to \(\epsilon^{-1}=4/\beta\) at the critical temperature. 
Thus, one way to identify the critical temperature is to look at the intersections of \(\epsilon^{-1}(\beta,L)\) with the line \(4/\beta\)~\cite{Weber1988} shown in Fig~\ref{fig:eps_inv_tbg} (a). This gives us a critical temperature of \(\beta_c\approx7.4\).

For the other fillings we find that the transitions are first order (see appendix~\ref{app:transition} for a detailed analysis). The phase transitions observed in the dielectric constant and in the order parameter occur at qualitatively indistinguishable temperatures. This is consistent with the absence of intermediate phases.

\section{Strong pinning limit}\label{sec:strong-pinning}

Next, we investigate whether a crystallised dielectric Laughlin state can be realized in \emph{any} moir\'e ideal Chern band at a relevant filling. For this, we consider the ``strong pinning limit'' of an AC band whose plasma analogy leads to a background charge density that is maximally inhomogeneous, as defined shortly. 
In the OCP, this leads to the strongest possible pinning of electrons to the background charge peaks, which should result in the highest transition temperatures thereby providing the best conditions for a dielectric Laughlin state.

\subsection{Model}

The effective background charge distribution in the plasma analogy of chiral TBG (shown in Fig~\ref{fig:representation} (b)) has areas with very large positive and very large negative charge density. 
Motivated by this, we consider a model of an AC band for which the plasma analogy of its Laughlin state has a periodic background charge distribution $\rho(\Vec{r})$ given by one ion of large negative charge $q_{\rm ion}\gg1$ and small radius $\sigma\ll a$ in each unit cell and a uniform positive background charge such that the total charge per unit cell is  $-1/m$. The magnetic field that results in an AC band whose Laughlin state matches this model is simply proportional to this charge distribution $B(\Vec{r})=-2\pi m\rho(\Vec{r})$ (see Eq~\eqref{eq:plasma_AC}).

In the limit of large ion charges and small radii, the pinning is so strong that the particles are tightly bound to the minima of the background potential and their fluctuations around these minima become irrelevant (see appendix~\ref{app:lcg} for the derivation). 
Thus, the system approaches a lattice model where the particles sit at the discrete positions at the ion centers and hop between those. The resulting system is analogous to the plasma analogy of Laughlin states on lattices~\cite{lattice_Ji_Wang_2026}.
In this discrete limit, particles at different lattice sites still interact via the logarithmic Coulomb interaction. However, unlike in the hard-core lattice Coulomb gas, particles can still occupy the same lattice site with a large but finite interaction energy. This is important at $\nu=1$.  For $\nu<1$, the double-occupancy is suppressed by the large on-site interaction compared to the hopping between vacant lattice sites, and the hard-core limit with infinite on-site interaction energy can be taken.

\subsection{Results}

We repeat the same analysis as for the plasma analogy of chiral TBG for this system of $N$ particles hopping on a lattice. The system is placed in periodic boundaries with $N_{\rm uc}$ lattice points in them. Again, we simulate canonical ensembles of this system using classical Markov chain Monte Carlo techniques. Then, we compute the dielectric constant~\eqref{eq:eps_inv} and order parameter~\eqref{eq:m} to determine phase transitions of this lattice gas for different partial filling fractions \(\nu=N/N_{\rm uc}<1\).

\begin{figure}
    \centering
    \includegraphics[width=\linewidth,trim={0.2cm 0 0.2cm 0},clip]{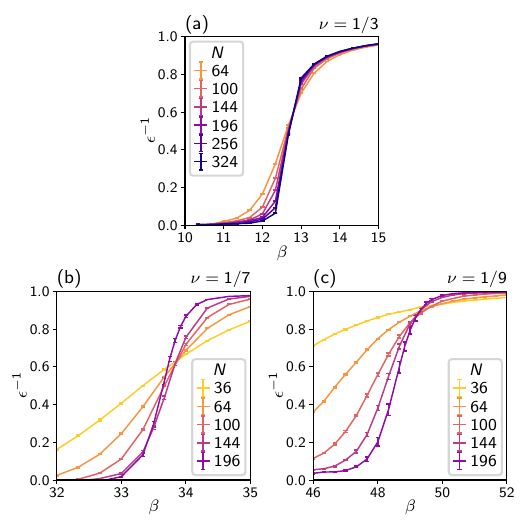}%
    \caption{$\epsilon^{-1}$ of the lattice Coulomb gas depending on temperature and system size for different moiré cell fillings \(\nu\).}
    \label{fig:eps_inv_lattice}
\end{figure}

\begin{figure}
    \centering
    \includegraphics[width=\linewidth,trim={0.2cm 0 0.2cm 0},clip]{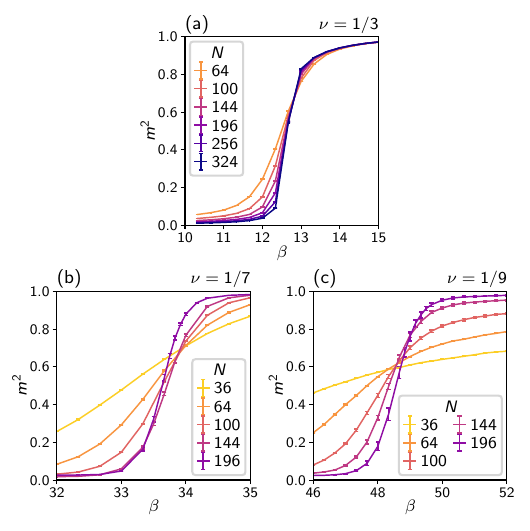}%
    \caption{Order parameter of the lattice Coulomb gas depending on temperature and system size for different moiré cell fillings \(\nu\).}
    \label{fig:order_param_lattice}
\end{figure}

The results are shown in Fig~\ref{fig:eps_inv_lattice} and Fig~\ref{fig:order_param_lattice} and are qualitatively similar to those in section~\ref{sec:chiral-tbg} on chiral TBG. 
All filling fractions feature clear phase transitions in both $\epsilon^{-1}$ and $m^2$. For each filling, they occur at critical $\beta$ values smaller than that of chiral TBG. 
This confirms that the strong pinning enhances the critical temperature of the dielectric phase even more than the chiral TBG model.
Nevertheless, for all investigated filling fractions, the critical $\beta$ values still remain significantly higher than those corresponding to the physical Laughlin state $\beta_{\text{eff}}=2m$. 

We again investigate the properties of the phase transitions and observe first order transitions for all three fillings (see appendix~\ref{app:transition} for a detailed analysis). As in the chiral TBG case, the transitions between the plasma and dielectric phases and between the disordered and ordered phases occur at indistinguishable temperatures for all fillings which is again consistent with the absence of intermediate phases.

The system we study at filling $\nu=1/3$ coincides with the $f=1/3$ fractional Coulomb gas that has previously been studied in Ref~\cite{LeeTeitel1992}. They observe a second order transition. Instead, we observe a first order transition (see appendix~\ref{app:transition}). Though, as the transition is very weakly first order our observations are consistent with theirs for the smaller system sizes that were studied in Ref~\cite{LeeTeitel1992}. For these sizes we observe large deviations from the first order characteristics that explain the second order features they observe.

At $\nu=1$ we can identify the phase transition analytically. Due to the finite on-site interaction energy $V_0$, particles can doubly occupy the same lattice site and leave a hole behind. For strong on-site repulsion $V_0\gg1$ these excited particle-hole pairs are dilute. Further, in a dielectric phase, the large energy cost for excited particle-hole pairs suppresses screening which results in $\epsilon^{-1}\approx1$. Analogous to the argument in Ref~\cite{Alastuey1988}, it then follows that in a box of size $L$ the free energy of such an excited particle-hole pair is $V_0+\ln L-2T\ln L^2$. The contributions come from the on-site repulsion, the logarithmic Coulomb interaction between the excited particle and the hole, and the entropy from placing each of them independently somewhere in the box. 
The logarithmic terms exceed the constant on-site repulsion in the thermodynamic limit. Therefore, the system undergoes a BKT transition at $T=1/4$ as the free energy of the excited particle and hole pair becomes negative for higher temperatures. 

\section{Discussion}\label{sec:conclusion}

We summarize our findings in the phase diagrams of the studied OCPs in Fig 1. It shows the determined phase transitions between the two observed phases.
We see that the inhomogeneous effective charge background in chiral TBG indeed strongly enhances the transition temperature where the OCP stops being a plasma compared to the uniform case. The strong inhomogeneity of the strong pinning limit then further enhances this transition temperature, stabilizing the dielectric phase at even larger temperatures.

Despite these enhancements, the OCPs at the effective temperatures of the generalized Laughlin states in moir\'e ideal Chern bands lie in the hot plasma phase at all studied fillings $\nu=1,1/3,1/7$ and $1/9$. 
Therefore, the generalized Laughlin states at these fillings robustly remains an incompressible fractional quantum Hall liquid even in the inhomogeneous moir\'e ideal Chern bands.

We did not investigate intermediate filling fractions, like \(\nu=1/5\). At these fillings, the background potential and the Wigner crystal are incommensurate, and therefore, we expect the ground state to be frustrated. This should hinder crystallization and reduce the transition temperature of the OCP at these fillings compared to the fillings we studied.
Thus, the OCPs corresponding to the Laughlin states at these fillings should also remain in the hot plasma phase.

For small fillings $\nu\to0$ the effect of the periodic background becomes weaker and the transition temperature of the OCP must approach its uniform limit $\beta_c\approx140$.
As can be seen in Fig\ref{fig:summary}, for our smallest filling, $\nu=1/9$, the transition temperatures of both models are already approaching this limit.
We therefore conclude that the filling fractions at which the Laughlin state ceases to describe an incompressible fractional quantum Hall liquid does not differ substantially from its uniform limit of $\nu \lesssim 1/70$.

Further, we expect that these conclusions hold for all moir\'e ideal Chern bands. 
It is physically reasonable that the lattice Coulomb gas resulting from the strong pinning limit should give the upper bound for the transition temperatures of other OCPs in triangular background potentials at the respective fillings. 
The proof of this remains an open question. 

Despite the generalized Laughlin states not undergoing phase transitions at relevant fillings in the moir\'e systems, such phase transitions might be realised in related systems. As the effective temperature of the plasma analogy is related to the magnetic flux in the AC band, the Laughlin states in systems that realise AC bands with multiple flux quanta per unit cell could feature the studied phase transition as seen in the phase diagram in Fig~\ref{fig:summary} which is in agreement with recent analysis of these systems~\cite{agreeing_Iyer_Mora_Guerci_2026}. 
Such AC bands with higher flux have also been the focus of other analysis and may be realised in designed cold atom systems~\cite{cold_atoms_Cooper_2011,higher_flux_Cooper_Moessner_2012,higher_flux_Sarkar_Wan_Wu_Lin_Sun_2025,cold_atoms_Sommer_Cooper_2026,agreeing_Iyer_Mora_Guerci_2026}.
Further effects of band properties on FCIs and possible related instabilities have also received attention recently~\cite{stability_He_Simon_Parameswaran_2025,stability_Morales-Durán_Wolf_Shi_Soejima_Millis_Cano_2026,stability_Shi_Cano_Morales-Durán_2026,agreeing_Iyer_Mora_Guerci_2026}.

\begin{acknowledgments}
We thank Inti Sodemann and Saranyo Moitra for our discussions, their insight on the topic and suggestions that lead to the final conclusions. Some of the computing for this project was performed on the Sherlock cluster. We would like to thank Stanford University and Stanford Research Computing for providing computational resources and support that contributed to these research results.
\end{acknowledgments}

\appendix
\section{Derivation of the strong pinning limit}\label{app:lcg}

We consider the system of charged particles with charge +1 in a background potential generated by a static periodic background charge density (with lattice constant $a$). We place the entire system in periodic boundaries that are commensurate with the periodicity of the charge density. For consistency overall charge neutrality is needed. Then, the energy of the system is
\begin{equation}
    U(\Vec{r}_1,...,\Vec{r}_N)=\sum_{i<j}V_{\rm int}(\Vec{r}_i-\Vec{r}_j)+\sum_iV_{\rm ext}(\Vec{r}_i).
\end{equation}
The divergent part of the long range logarithmic interactions exactly cancels the contribution from the external potential due to the average background charge density. The remaining interaction potential is periodic in the periodic boundaries and the remaining external potential is generated by the charge density after the average charge density is subtracted. Thus, this external potential has the same periodicity as the background charge density. We explore the limit in which the periodic background potential has deep minima i.e. strongly pins the particles.

A choice for the external potential with deep minima is the potential generated by a triangular lattice of very negative ions with charge $-q_{\rm ion}$ and $q_{\rm ion}\gg1$ (placed at the lattice points $\Vec{R}_l$) that are uniformly smeared out over a small disc of radius $\sigma>0$. We can choose $q_{\rm ion}$ to be arbitrarily large by introducing an overall uniform positive background charge distribution with total charge $q_{\rm bg}$ per unit cell. To achieve a filling of $\nu$ itinerant particles per unit cell, for charge neutrality we need $\nu+q_{\rm bg}-q_{\rm ion}=0$. Around the minima, the periodic external potential is rotationally symmetric to second order and has contributions from the negative charge density $q_{\rm ion}/(\pi\sigma^2)$, the positive charge density $q_{\rm bg}/A_{\rm uc}$ and the average itinerant charge density $\nu/A_{\rm uc}$. Thus, around the minimum at $\Vec{R}_l$, the external potential can be expanded as
\begin{equation}
    V_{\rm ext}(\Vec{R}_l+\Vec{u})=\frac{q_{\rm ion}}{2\sigma^2}\left(1-\frac{\pi\sigma^2}{A_{\rm uc}}\right)|\Vec{u}|^2+\mathcal{O}(|\Vec{u}|^6).
\end{equation}
Let $\alpha=q_{\rm ion}\left(1-\frac{\pi\sigma^2}{A_{\rm uc}}\right)$ and for small $\pi\sigma^2<A_{\rm uc}$ and $q_{\rm ion}\gg1$ we get $\alpha\gg1$. Due to the six-fold rotational symmetry and the Poisson equation, the next order in the Taylor expansion of the potential around the minimum can only be of sixth order. Thus, this approximation holds very well inside the disc of radius $\sigma$ because the next order corrections inside the disc come from the periodic contribution of the lattice and will hence be of order $(\sigma/a)^6$.

We represent the particle positions $\Vec{r}_i$ by the label $l_i$ of the lattice point $\Vec{R}_{l_i}$ that is closest to them and the relative coordinate $\Vec{u}_i$ which lies in the Wigner-Seitz cell (WS). The positions are then
\begin{equation}
    \Vec{r}_i=\Vec{R}_{l_i}+\Vec{u}_i.
\end{equation}

We can estimate which distances of particles from the lattice points typically contribute to the partition function. This depends on how many particles are close to the same minimum. For this estimate, we disregard the interactions between particles in separate minima. For one particle in the minimum the radial weight is simply $u\exp\left(-\frac{\beta\alpha}{2\sigma^2}u^2\right)$. Thus, the typical contribution comes from $u\sim\frac{\sigma}{\sqrt{\beta\alpha}}$. 

For more particles the typical distance of the furthest particle from the lattice point increases. Let us focus on the case of many particles $n$ in the same minimum. Then, we can use the fact that the quadratic potential is generated by a uniform charge distribution with charge density $\alpha/(\pi \sigma^2)$. Thus, the particles will arrange in such a way to have the same but opposite average charge density as this background. This results in a typical nearest neighbour distance of $\sigma\sqrt{\pi/\alpha}$ and a typical largest distance from the centre of $\sigma\sqrt{n/\alpha}$. 

First, this estimate justifies the quadratic expansion of the potential around the minima because contributions from deviations larger than $|\Vec{u}|>C\sigma/\sqrt{\beta\alpha}$ for large $C$ only contribute to the partition function on the order $e^{-C^2/2}$ and are thus negligible. Moreover, it justifies the expansion $V_{\rm int}(\Vec{R}_{l_i}-\Vec{R}_{l_j}+\Vec{u}_i-\Vec{u}_j)=V_{l_i,l_j}+\Vec{\nabla}V_{l_i,l_j}\cdot(\Vec{u}_i-\Vec{u}_j)+\frac{1}{2}(\Vec{u}_i-\Vec{u}_j)^TH_{l_i,l_j}(\Vec{u}_i-\Vec{u}_j)+...$ with $V_{l,l'}:=V_{\rm int}(\Vec{R}_{l}-\Vec{R}_{l'})$  and the gradient $\Vec{\nabla}V_{l,l'}$ and the Hessian $H_{l,l'}$ of $V_{\rm int}$ at the respective point $\Vec{R}_{l}-\Vec{R}_{l'}$. This is justified as $|\Vec{R}_{l_i}-\Vec{R}_{l_j}|\sim a$ and $|\Vec{u}_i-\Vec{u}_j|\sim \sigma/\sqrt{\alpha}$ so $|\Vec{u}_i-\Vec{u}_j|\ll|\Vec{R}_{l_i}-\Vec{R}_{l_j}|$.

We then find an effective energy associated to the discrete lattice site indices by integrating out the relative degree of freedom:
\begin{widetext}
\begin{align}
    e^{-\beta U_{\rm eff}(l_1,...,l_N)}&=\int_{\rm WS}\prod_i\left[\frac{\d^2\Vec{u}_i}{A_{\rm uc}}e^{-\frac{\beta\alpha}{2\sigma^2}|\Vec{u}_i|^2}\right]\exp\left(-\beta\sum_{i<j}V_{\rm int}(\Vec{R}_{l_i}-\Vec{R}_{l_j}+\Vec{u}_i-\Vec{u}_j)\right).
\end{align}
\end{widetext}
Now, we treat the interaction between particles at different lattice points as a perturbation of the system with particles that only interact when they are at the same lattice point. Using the expansion of the interaction potential and expanding the effective energy in a perturbative expansion, we get
\begin{widetext}
\begin{align}\label{eq:app-boltzmann-weight-expansion}
    e^{-\beta U_{\rm eff}(l_1,...,l_N)}&:=\exp\left(-\beta\sum_{i<j,l_i\neq l_j}V_{l_i,l_j}\right)\int_{\rm WS}\prod_i\frac{\d^2\Vec{u}_i}{A_{\rm uc}}\exp\left(-\frac{\beta\alpha}{2\sigma^2}\sum_i|\Vec{u}_i|^2-\beta\sum_{i<j,l_i=l_j}V_{\rm int}(\Vec{u}_i-\Vec{u}_j)\right)\notag\\
    &\times\left[1-\beta\sum_{i<j,l_i\neq l_j}\left(\left\langle\Vec{\nabla}V_{l_i,l_j}\cdot(\Vec{u}_i-\Vec{u}_j)\right\rangle_{0,\{l_i\}}+\frac{1}{2}\left\langle(\Vec{u}_i-\Vec{u}_j)^TH_{l_i,l_j}(\Vec{u}_i-\Vec{u}_j)\right\rangle_{0,\{l_i\}}+...\right)\right].
\end{align}
\end{widetext}
For a fixed configuration $\{l_i\}$ the expectation values $\langle...\rangle_{0,\{l_i\}}$ are taken with respect to the Boltzmann weight 
\begin{equation}
    \exp\left(-\frac{\beta\alpha}{2\sigma^2}\sum_i|\Vec{u}_i|^2-\beta\sum_{i<j,l_i=l_j}V_{\rm int}(\Vec{u}_i-\Vec{u}_j)\right).
\end{equation} 
The linear and quadratic terms in $\Vec{u}_i$ in Eq~\eqref{eq:app-boltzmann-weight-expansion} lead to higher order corrections in $\alpha^{-1}$ so we drop them.

The remaining integral over the $\Vec{u}_i$ can be rewritten as
\begin{align}
    \int_{\rm WS}\prod_i\frac{\d^2\Vec{u}_i}{A_{\rm uc}}=\prod_l\int_{\rm WS}\prod_{i,l_i=l}\frac{\d^2\Vec{u}_i}{A_{\rm uc}}
\end{align}
where the first product runs over all lattice sites. We notice that the integral does not depend on the lattice site but only on the number of particles at that site and we define
\begin{widetext}
\begin{align}
    e^{-\beta U_0(n)}:=\int_{\rm WS}\prod_{i=1}^n\frac{\d^2\Vec{u}_i}{A_{\rm uc}}\exp\left(-\frac{\beta\alpha}{2\sigma^2}\sum_i|\Vec{u}_i|^2-\beta\sum_{i<j,l_i=l_j}V_{\rm int}(\Vec{u}_i-\Vec{u}_j)\right).
\end{align}
\end{widetext}
Thus, the effective energy becomes
\begin{equation}
    U_{\rm eff}(l_1,...,l_N)=\sum_l U_0(n_l) + \sum_{i<j,l_i\neq l_j}V_{l_i,l_j}
\end{equation}
where $n_l=\sum_i\delta_{l,l_i}$ is the number of particles at lattice site $l$.

Here $U_0$ contains more than just two body interactions. Configurations with large $n_l$ come with large energy penalties, so we write the on-site energy as
\begin{equation}
    U_0(n)=nU_0(1)+{n\choose2}(U_0(2)-2U_0(1))+...
\end{equation}
and drop all following terms that correspond to three body and higher interactions. The first term contributes as a constant on-site potential so we can absorb it. Let $V_0=U_0(2)-2U_0(1)$. Then the second term is a two body on-site interaction term so that the effective energy in this approximation is
\begin{equation}
    U_{\rm eff}(l_1,...,l_N)=\sum_{i<j}\left( \delta_{l_i,l_j}V_0 + (1-\delta_{l_i,l_j})V_{l_i,l_j}\right).
\end{equation}
Due to the logarithmic interactions in $V_{l,l'}$ this is a lattice Coulomb-like gas but rather than being hard-core it allows double occupancy of the same lattice site with finite two body on-site interaction.

We can further determine the asymptotic behaviour of $V_0$ for $\alpha\gg1$ and $\sigma\ll a$:
\begin{widetext}
    \begin{align}
    e^{-\beta U_0(1)}&=\frac{1}{A_{\rm uc}}\int_{\rm WS}\d^2\Vec{u}e^{-\frac{\beta\alpha}{2\sigma^2}|\Vec{u}|^2}\approx\frac{1}{A_{\rm uc}}\int_{\mathbb{R}^2}\d^2\Vec{u}e^{-\frac{\beta\alpha}{2\sigma^2}|\Vec{u}|^2}=\frac{\sigma^2}{A_{\rm uc}}\frac{2\pi}{\beta\alpha}\notag\\
    e^{-\beta U_0(2)}&=\frac{1}{A_{\rm uc}^2}\int_{\rm WS\times WS}\d^2\Vec{u}_1\d^2\Vec{u}_2e^{-\frac{\beta\alpha}{2\sigma^2}(|\Vec{u}_1|^2+|\Vec{u}_2|^2)-\beta V_{\rm int}(\Vec{u}_1-\Vec{u}_2)}\notag\\
    &\approx\frac{1}{A_{\rm uc}^2}\int_{\mathbb{R}^2\times\mathbb{R}^2}\d^2\Vec{u}_1\d^2\Vec{u}_2e^{-\frac{\beta\alpha}{2\sigma^2}(|\Vec{u}_1|^2+|\Vec{u}_2|^2)+\beta\ln\frac{|\Vec{u}_1-\Vec{u}_2|}{a}}=\frac{\sigma^4}{A_{\rm uc}^2}\left(\frac{2\pi}{\beta\alpha}\right)^2\left(\frac{4\sigma^2}{\beta\alpha a^2}\right)^{\frac{\beta}{2}}\Gamma\left(1+\frac{\beta}{2}\right)\notag\\
    V_0&=U_0(2)-2U_0(1)=-\frac{1}{\beta}\ln\left(\left(\frac{4\sigma^2}{\beta\alpha a^2}\right)^\frac{\beta}{2}\Gamma\left(1+\frac{\beta}{2}\right)\right)\sim\frac{1}{2}\ln\left[\alpha\left(\frac{a}{\sigma}\right)^2\right].
\end{align}
\end{widetext}
Here, we use that contributions to the integral over $\mathbb{R}^2$ from outside the Wigner-Seitz cell are negligible so we can extend the domain of the integral from the Wigner-Seitz cell to all of $\mathbb{R}^2$.

We can derive from linear response that the dielectric constant for this lattice system is obtained in the same way as for the continuum model by following the derivation in the supplementary material of \cite{moitra2025} and replace the integrals by sums over lattice sites. 

We still consider the system in periodic boundaries with a total of $N_{\rm uc}$ lattice sites. The system has charge density $\rho(\Vec{R}_l)$ at the lattice site $\Vec{R}_l$. To obtain the dielectric response of the system, consider the perturbation by a small point like test charge $+q$ placed at the origin. This results in a change in potential energy by $\delta U=\sum_{l}qV_{\rm int}(\Vec{R}_l)\rho(\Vec{R}_l)$ where the sum runs over all lattice sites. To linear order this induces the charge density 
\begin{widetext}
\begin{align}
    \delta\langle\rho(\Vec{R}_l)\rangle&=-\beta\left[\langle\rho(\Vec{R}_l)\delta U\rangle_0-\langle\rho(\Vec{R}_l)\rangle_0\langle\delta U\rangle_0\right]=-\beta q\sum_{l'}V_{\rm int}(\Vec{R}_{l'})\left[\langle\rho(\Vec{R}_l)\rho(\Vec{R}_{l'})\rangle_0-\langle\rho(\Vec{R}_l)\rangle_0\langle\rho(\Vec{R}_{l'})\rangle_0\right]
\end{align}
\end{widetext}
where the expectation $\langle...\rangle_0$ is taken with respect to the unperturbed system. This results in a total potential from the test charge and the induced charge density
\begin{align}
    V_{\rm tot}(\Vec{R}_l)&=qV_{\rm int}(\Vec{R}_l)+\sum_{l''}V_{\rm int}(\Vec{R}_l-\Vec{R}_{l''})\delta\langle\rho(\Vec{R}_{l''})\rangle\notag\\
    &=:\sum_{l'}q\epsilon^{-1}(\Vec{R}_l,\Vec{R}_{l'})V_{\rm int}(\Vec{R}_{l'}).
\end{align}
This gives us the dielectric response function
\begin{equation}
    \epsilon^{-1}(\Vec{R}_l,\Vec{R}_{l'})=\delta_{l,l'}-\beta\sum_{l''}V_{\rm int}(\Vec{R}_l-\Vec{R}_{l''})S(\Vec{R}_{l''},\Vec{R}_{l'})
\end{equation}
with the two point connected correlation function $S(\Vec{R}_{l},\Vec{R}_{l'})=\langle\rho(\Vec{R}_l)\rho(\Vec{R}_{l'})\rangle_0-\langle\rho(\Vec{R}_l)\rangle_0\langle\rho(\Vec{R}_{l'})\rangle_0$.

As the system is lattice translational invariant we have $\epsilon^{-1}(\Vec{R}_l,\Vec{R}_{l'})=\epsilon^{-1}(\Vec{R}_l-\Vec{R}_{l'})$ and define the Fourier transform 
\begin{align}
    \epsilon^{-1}(\Vec{q})&=\frac{1}{N_{\rm uc}}\sum_{l,l'}e^{-i\Vec{q}\cdot(\Vec{R}_l-\Vec{R}_{l'})}\epsilon^{-1}(\Vec{R}_l-\Vec{R}_{l'})\notag\\
    &=1-\beta V_{\rm int}(\Vec{q})S(\Vec{q})
\end{align}
with the Fourier transform of the interaction potential and the Fourier transform of the two point correlation function (the static structure factor) defined analogously to $\epsilon^{-1}(\Vec{q})$. Now the dielectric constant is defined in the thermodynamic limit as $\epsilon^{-1}=\lim\limits_{\Vec{q}\to\Vec{0}}\epsilon^{-1}(\Vec{q})$. The discrete Fourier transform of $V_{\rm int}$ has the same small $\Vec{q}$ dependence as the continuum Fourier transform. Thus, we still have $V_{\rm int}(\Vec{q})\approx\frac{2\pi}{|\Vec{q}|^2}$ for small $\Vec{q}$ which recovers the same formula as in the continuum system
\begin{equation}
    \epsilon^{-1}=1-2\pi\beta\lim\limits_{\Vec{q}\to\Vec{0}}\frac{S(\Vec{q})}{|\Vec{q}|^2}.
\end{equation}

The same result may be obtained by expanding the dielectric constant of the continuum system in powers of the relative coordinates $\Vec{u}_i$. Then, the leading contribution is the same as the dielectric constant of the discrete system determined here with corrections of order $\mathcal{O}(\alpha^{-1}\sigma^2/a^2)$.

Now, consider the integer filled case where we have as many particles as lattice points. The ordered state is simply each lattice point containing one particle. The basic excitation of this state is a particle-hole pair consisting of one doubly occupied and one vacant lattice point. In a system of size $L$ the energy cost to create such a pair is of order $\Delta E=V_0+\ln(L/a)$ whereas the gain in entropy is on the order of $2\ln (L/a)^2$ for the particle and the "free" hole which results in a free energy cost of the pair on the order of $\Delta F=V_0+(1-4T)\ln(L/a)$ \cite{Alastuey1988}. Here we see that the on-site interaction is not relevant in the thermodynamic limit and we get that the system has a BKT transition at $T_{BKT}=1/4$.

\section{Simulations}\label{app:simulations}

We use Markov chain Monte Carlo simulations (MCMC) to investigate the phase diagram of two models: the OCP in a background potential from the plasma analogy of chiral TBG and the lattice model described above which results from a strong pinning limit of the OCP in a periodic background. 

We perform these simulations in periodic boundary conditions to reduce finite size effects. At each step, we propose an updated position for one random particle. For the lattice system the proposed position is one random nearest neighbour. For the continuous system the proposed position contains two contributions. First, a step drawn from a symmetric Gaussian distribution. Then, with a fixed jump probability, a jump by one random nearest neighbour lattice translation is added to the Gaussian step. This helps to equilibrate the configurations in the partially filled cases to an ordered state when the particles are bound to minima of the background potential. 

The update from the prior configuration $\{\Vec{r}_i^{\rm old}\}$ to the new configuration $\{\Vec{r}_i^{\rm new}\}$ is accepted with the Metropolis-Hastings probability $P({\rm accept})=\min\{1,\exp[-\beta(U(\{\Vec{r}_i^{\rm new}\})-U(\{\Vec{r}_i^{\rm old}\}))]\}$~\cite{metropolis_hastings_Metropolis_Rosenbluth_Rosenbluth_Teller_Teller_1953,metropolis_hastings_Hastings_1970}. The initial configurations were all sampled uniformly random ensuring no double occupation in the initial configuration for the lattice system.

The length of the Gaussian steps strongly affects the acceptance rate which should be kept at a moderate value for optimal results. To ensure this, we use an adaptive MCMC algorithm. After an initial burn-in time, the standard deviation of the Gaussian step (step length) is periodically adjusted in order to keep a desired moderate acceptance rate. The step length is increased (decreased) if the acceptance rate is too large (small). Further, the step length is kept between zero and a maximum step length comparable to the size of a unit cell, to prevent run-away adjustments. For the $k$-th adjustment the step length is increased or decreased by $1/\sqrt{k}$. This ensures that the size of adjustments decreases but that at any time consecutive adjustments can still grow without bound (apart from the fixed enforced bounds). We adopt this adaptation method from~\cite{Roberts01012009}. 

Moreover, to improve equilibration we use parallel tempering. For this, chains at different inverse temperatures $\beta_k$ each with configuration $\{\Vec{r}_i^k\}$ are simulated simultaneously. The configurations of simulations with neighbouring temperatures are periodically swapped with the probability $P({\rm swap})=\min\{1,\exp[-(\beta_k-\beta_{k+1})(U(\{\Vec{r}_i^{k+1}\})-U(\{\Vec{r}_i^k\}))]\}$. The swapping starts from the largest $\beta_k$ towards the smallest. 

The hyper parameters are the probability for nearest-neighbour jumps in the continuum system, the optimal acceptance rate for the adaptive algorithm, the maximum step-length, the burn-in time, the time between step length adjustments and the time between temperature swaps. All of them are fixed by hand to produce stable results. 

In order to treat the long range logarithmic interactions in periodic boundaries, we use the Ewald summation which removes the divergence of summing periodic copies of the logarithm~\cite{GRONBECHJENSEN1999115}. 
Consider triangular periodic translations \(\Vec{L}_{1/2}\) with \(|\Vec{L}_{1/2}|=L,\ \Vec{L}_1\cdot\Vec{L}_2=L^2/2\) and coordinates aligned such that the $x$-axis coincides with one of the translation vectors. With this choice the Ewald potential between two equally charged particles separated by \(\Vec{r}=(x,y)\) is
\begin{widetext}
\begin{equation}\label{eq:Ewald_summation}
    V_{\rm Ewald}\left(\frac{\Vec{r}}{L}\right)=\frac{2\pi}{\sqrt{3}}\left(\frac{y}{L}\right)^2 - \frac{1}{2}\sum_{k=-\infty}^{+\infty}\ln\frac{\cosh\left(2\pi\left(\frac{y}{L}+\frac{\sqrt{3}}{2}k\right)\right) - \cos\left(2\pi\left(\frac{x}{L}+\frac{1}{2}k\right)\right)}{\cosh\left(\sqrt{3}\pi k\right)}.
\end{equation}
\end{widetext}

For all simulations whose data is shown in the figures we estimated the integrated autocorrelation time between samples \(\tau_{\rm inf}\) and effective sample size \(N_{\rm eff}=N_{\rm samples}/(2\tau_{\rm inf})\) \cite{Sokal1997} as a diagnostics for the quality of these simulations. In the \(\nu=1/7\) and \(\nu=1/9\) cases for the largest sizes we could not estimate the autocorrelation time because of the metastability of the competing phases in the first order phase transitions and the resulting critical slowing down of the simulations. For all other sizes and temperatures the effective sample size is at least \(N_{\rm eff}>10^3\). All errors in the figures are estimated as the standard error of ten independent repetitions of the simulations with identical parameters and uniform i.i.d.\ initial particle configurations. We determine the intra-chain variance from blocking the data and in order to account for differences in runtime between the independent simulations, the means of the individual simulations are weighted by the inverse of this variance to compute the combined mean of the independent repetitions.

In the system of interacting particles in a triangular periodic background with \(\nu=1/m\) particles per unit cell of the background lattice \eqref{eq:boltzmann_weight}, the ground state of the interaction potential is the triangular Wigner crystal.  Let \(\Vec{a}_{1,2}\) be the primitive lattice translations of the triangular background lattice with \(|\Vec{a}_1|=|\Vec{a}_2|=a,\Vec{a}_1\times\Vec{a}_2=\sqrt{3}a^2/2=A_{\rm uc}\), then the lattice translations of the Wigner crystal at filling \(\nu\) are \(\Vec{\tilde{a}}_1,\Vec{\tilde{a}}_2\) with \(|\Vec{\tilde{a}}_1|=|\Vec{\tilde{a}}_2|=\tilde{a},\Vec{\tilde{a}}_1\times\Vec{\tilde{a}}_2=\sqrt{3}\tilde{a}^2/2\stackrel{!}{=}A_{\rm uc}/\nu=mA_{\rm uc}\). We can express the \(\Vec{\tilde{a}}_i\) in terms of the \(\Vec{a}_i\) and from the condition that the Wigner crystal is triangular we obtain the form \(\Vec{\tilde{a}}_1=n_1\Vec{a}_1+n_2\Vec{a}_2,\ \Vec{\tilde{a}}_2=-n_2\Vec{a}_1+(n_1+n_2)\Vec{a}_2\). This corresponds to the correct filling when
\begin{equation}\label{eq:comm_cond}
    n_1^2+n_2^2+n_1n_2=m.
\end{equation} 

The ground state of the external potential is one where the particles are at the global minima of the external potential. In our case there is one global minimum per unit cell and we choose our coordinates such that it is at integer coordinates in the \(\Vec{a}_{1/2}\) basis. Thus, for the ground state configurations of the interaction potential to also be ground state configurations of the external potential so that these do not compete at low temperatures, we need that the \(\Vec{\tilde{a}}_{1/2}\) are integer combinations of the \(\Vec{a}_{1,2}\). Thus, we get commensurate fillings \(\nu=1/m\) when \eqref{eq:comm_cond} has an integer solution \(n_1,n_2\in\mathbb{Z}\). For any such solution, \((n_2,n_1)\) is clearly also a solution. For several fillings the two resulting Wigner crystals from these two solutions coincide if any of the following conditions hold \(n_1=0,n_2=0,n_1=\pm n_2,2n_1+n_2=0\), or \(n_1+2n_2=0\). For other fillings there are two degenerate \(\nu\) filled Wigner crystals that are mirror images of each other. The first commensurate fillings and the associated solutions of \eqref{eq:comm_cond} are shown in table \ref{tab:comm_fillings}.
\begin{table}
    \centering
    \begingroup
    \setlength{\tabcolsep}{6pt}
    \renewcommand{\arraystretch}{2}
    \begin{tabular}{c|ccccc}
      \(m\) & 1 & 3 & 4 & 7 & 9 \\\hline
      \((n_1,n_2)\) & (1,0) & (1,1) & (2,0) & (2,1) or (1,2) & (3,0)
    \end{tabular}
    \endgroup
    \caption{List of \(m\) that lead to commensurate \(\nu=1/m\) filled Wigner crystals of the triangular background lattice together with the respective solutions of \eqref{eq:comm_cond} giving the Wigner lattice translations.}
    \label{tab:comm_fillings}
\end{table}

In order to observe the translational symmetry breaking we impose triangular periodic boundary conditions that are commensurate with the Wigner crystal and thus also the background lattice. We use two ways to obtain this. For the first one, the torus is spanned by \(\Vec{L}_i=L\Vec{a}_i\) so we consider a grid of \(L\times L\) unit cells of the background lattice. In order for these boundary conditions to be commensurate with the Wigner lattice it is sufficient for \(L\) to be a multiple of \(m\) which results in a system of \(N=L^2/m\) particles. For larger \(m\) this sequence of possible system sizes increases quickly (e.g. for \(m=7\) with these PBC we get \(N=7,28,63,112,...\)). These large systems have long equilibration and autocorrelation times in the simulations and it is therefore difficult to obtain good results. To get intermediate system sizes in these cases we also consider periodic boundaries spanned by \(\Vec{L}_i=k\Vec{\tilde{a}}_i\) resulting in systems with \(N=k^2\) particles. These second boundary conditions can break the symmetry between chiral Wigner crystals (e.g. in the \(m=7\) case) except for specific \(k\) where the boundaries are commensurate with both chiral crystals.

For the observables \eqref{eq:eps_inv}, \eqref{eq:m} we need the crystal momenta corresponding to the Wigner crystal \(\Vec{q}_\ast\) and the periodic boundaries \(\Vec{q}_{\rm min}\) which we use to approximate the \(\lim_{\Vec{q}\to\Vec{0}}\) in the dielectric constant. For the observables we calculate 
\begin{equation}
    \rho(\Vec{q}):=\sum_ie^{-i\Vec{q}\cdot\Vec{r}_i}
\end{equation}
for different momenta \(\Vec{q}\) from the simulated configurations of particles \(\{\Vec{r}_i,i=1,...,N\}\). Due to the six-fold rotational symmetry of the triangular lattice, for each momentum \(\Vec{q}\) the momenta generated by successive \(60\degree\) rotations \(C_6^n\Vec{q},\ n\in\{1,...,6\}\) result in the same 
\begin{equation}
    \langle|\rho(C_6^n\Vec{q})|^2\rangle=\langle|\rho(\Vec{q})|^2\rangle\quad\text{and}\quad|\langle\rho(C_6^n\Vec{q})\rangle|^2=|\langle\rho(\Vec{q})\rangle|^2.
\end{equation}
For any configuration \(\rho(C_6^3\Vec{q})=\rho(-\Vec{q})=\rho(\Vec{q})^\ast\) even without the average. But the remaining rotational symmetry is a statistical symmetry. Thus we can use the three momenta \(\Vec{q},C_6\Vec{q},C_6^2\Vec{q}\) to get more samples of \(\rho(\Vec{q})\) from each simulated configuration.

Let \(\Vec{b}_i\) be the dual basis to \(\Vec{a}_i\) with \(\Vec{a}_i\cdot\Vec{b}_j=2\pi\delta_{ij}\) then the crystal momenta corresponding to the Wigner crystal spanned by the basis \(\Vec{\tilde{a}}_{1,2}\) are 
\begin{equation}
    \Vec{q}_\ast=-\frac{n_2}{m}\Vec{b_1}+\frac{n_1}{m}\Vec{b}_2,
\end{equation}
and its symmetric images \(C_6^n\Vec{q}_\ast\). For a filling for which the resulting Wigner crystal is not chiral or for periodic boundary conditions that break the chiral symmetry we compute the order parameter as 
\begin{align}
    m^2&=\frac{1}{3}\sum_{n=1}^3m^2(C_6^n\Vec{q}_\ast)\notag\\
    &=\frac{1}{3}\sum_{n=1}^3\left\langle\frac{1}{N^2}\left|\sum_{i,j}e^{iC_6^n\Vec{q}_\ast\cdot(\Vec{r}_i-\Vec{r}_j)}\right|^2\right\rangle.
\end{align}
For a filling and periodic boundaries that are commensurate with two chiral Wigner crystals with corresponding crystal momenta \(\Vec{q}_{\ast+}\) and \(\Vec{q}_{\ast-}\) we compute the sum of the two order parameters corresponding to each order. This works because if the system is in one order, the other order parameter is zero. So in these cases we calculate
\begin{equation}
    m^2_{\rm chiral}=\frac{1}{3}\sum_{n=1}^3\left[m^2(C_6^n\Vec{q}_{\ast+})+m^2(C_6^n\Vec{q}_{\ast-})\right].
\end{equation}\par
For the dielectric constant, we find  the smallest non-zero momenta \(\Vec{q}_{\rm min}\) that are commensurate with the periodic boundaries in order to approximate the \(\lim_{\Vec{q}\to\Vec{0}}S(\Vec{q})/|\Vec{q}|^2\). In general, we have \(S(\Vec{q})\sim A|\Vec{q}|^2\) as \(\Vec{q}\to\Vec{0}\). So a more precise method would be to evaluate \(S(\Vec{q})\) at several higher harmonics of \(\Vec{q}_{\rm min}\) and then extrapolate \(S(\Vec{q})/|\Vec{q}|^2\) to zero but we found that just evaluating at \(\Vec{q}_{\rm min}\) is sufficient for our analysis. In the first periodic boundaries spanned by \(\Vec{L}_i=L\Vec{a}_i\) the relevant momenta are simply
\begin{equation}
    \Vec{q}_{\rm min}=\frac{\Vec{b_1}}{L}
\end{equation}
and its images under \(C_6\) rotation (\(\Vec{b}_2/L,(\Vec{b}_1+\Vec{b}_2)/L,...\)). For the other periodic boundaries given by \(\Vec{L}_i=k\Vec{\tilde{a}}_i\) we find \(\Vec{q}_{\rm min}\) from \(\Vec{q}_{\rm min}\cdot\Vec{L}_1=2\pi,\quad \Vec{q}_{\rm min}\cdot\Vec{L}_2=0\) and its rotated images. We then compute the dielectric constant as
\begin{widetext}
\begin{align}
    \epsilon^{-1}&=1-\frac{2\pi\beta}{|\Vec{q}_{\rm min}|^2}\frac{1}{3}\sum_{n=1}^3S(C_6^n\Vec{q}_{\rm min})=1-\frac{2\pi\beta}{|\Vec{q}_{\rm min}|^2}\frac{1}{3}\sum_{n=1}^3\frac{1}{A_{\rm sys}}\left[\left\langle\left|\sum_{i}e^{-iC_6^n\Vec{q}_{\rm min}\cdot\Vec{r}_i}\right|^2\right\rangle-\left|\left\langle\sum_{i} e^{-iC_6^n\Vec{q}_{\rm min}\cdot\Vec{r}_i}\right\rangle\right|^2\right].
\end{align} 
\end{widetext}

\FloatBarrier
\section{Analysis of the first order phase transitions}\label{app:transition}
In this appendix we analyse the phase transitions for $\nu=1/3,1/7$ and $1/9$ in more detail to show that they are first order transitions.

\begin{figure*}
    \centering
    \includegraphics[width=0.5\linewidth]{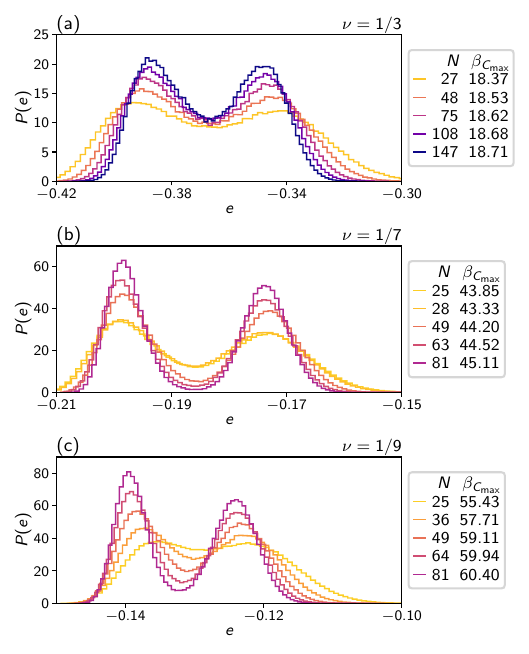}%
    \includegraphics[width=0.5\linewidth]{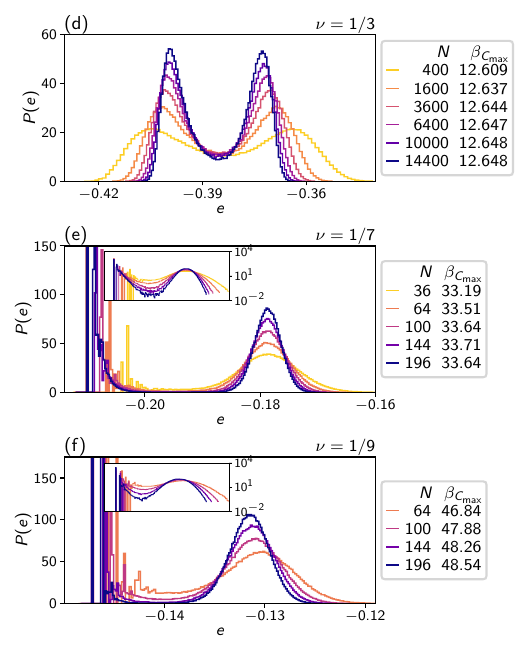}
    \caption{Histograms of the energy per particle of the OCP in the background from chiral TBG (a)-(c) and of the lattice Coulomb gas (d)-(f) at different fillings. For each system size with $N$ particles we use multi histogram reweighting~\eqref{eq:reweighting} to show the histograms at the finite size transition temperature estimate $\beta_{C_{\rm max}}$ at which the specific heat is maximal. The insets show the histogram on a log scale to better see the decreasing minima. In the lattice systems at $\nu=1/7$ and $1/9$ all the energies of the ordered phase coincide exactly and we observe an energy gap to the first dislocations.}
    \label{fig:e_hist}
\end{figure*}

For this we first look at the histograms of the energy per particle $e$ in Fig~\ref{fig:e_hist}. They are shown at temperatures $\beta_{C_{\rm max}}$ at which the specific heat $C=\beta^2(\langle E^2\rangle-\langle E\rangle^2)/N$ is maximal. The histograms at these temperatures $\beta_{C_{\rm max}}$ are obtained by reweighting the histograms $P_\beta(E)$ generated with the Monte Carlo simulations at the temperature $\beta$ using the formula
\begin{equation}\label{eq:reweighting}
    P_{\beta_{C_{\rm max}}}(E)=\frac{e^{-(\beta_{C_{\rm max}}-\beta)E}P_{\beta}(E)}{\sum_E e^{-(\beta_{C_{\rm max}}-\beta)E}P_{\beta}(E)}
\end{equation}
where the histograms from several temperature points are combined using multi-histogram methods.~\cite{FerrenbergSwendsen1989} The $\beta_{C_{\rm max}}$ are determined as the temperature for which the reweighted histograms result in the largest specific heat.

For each filling fraction in both models the histograms clearly feature two peaks that grow and narrow with increasing system size. For the fillings $\nu=1/7$ and $1/9$ the minima between the peaks decreases with system size (see the insets for the lattice model). These increasingly bimodal histograms indicate that the transitions are first order.

\begin{figure*}
    \centering
    \includegraphics[width=0.5\linewidth]{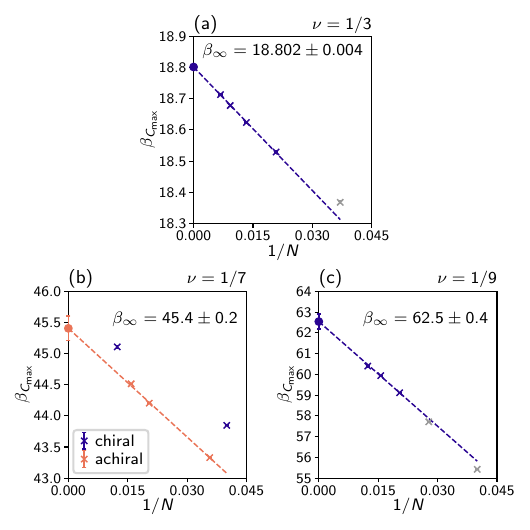}%
    \includegraphics[width=0.5\linewidth]{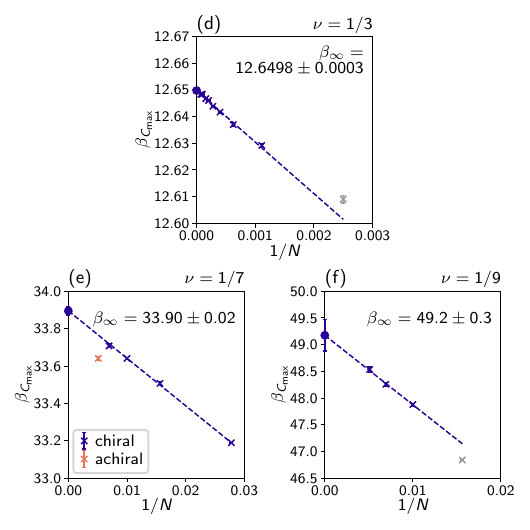}
    \caption{Finite size scaling of the transition temperature estimate $\beta_{C_{\rm max}}$ at different filling fractions of the OCP in the background coming from chiral TBG (a)-(c) and the lattice Coulomb gas (d)-(f). A linear fit of the form $\beta_{C_{\rm max}}=\beta_\infty-a/N$ is used to extrapolate to the transition temperature in the thermodynamic limit. The greyed out points are not included in the fits. For $\nu=1/7$ the scaling shows expected deviations between system sizes that allow for different degeneracies of the ordered phase therefore we only fit to the system sizes with the same degeneracy that have more points.}
    \label{fig:beta_c_L}
\end{figure*}

To further establish that the transitions are first order we inspect the expected scaling for several observables. First, we determine the temperature at which the specific heat is maximal $\beta_{C_{\rm max}}$. This is an estimate of the infinite size transition temperature $\beta_c$ and approaches it from below as $\beta_{C_{\rm max}}-\beta_c\propto L^{-d}$ in first order transitions.~\cite{LandauBinder} These temperatures are shown in Fig~\ref{fig:beta_c_L}. For each filling fraction the data fits well to the first order scaling regime. Linear fits of $\beta_{C_{\rm max}}$ vs $1/N$ are used to determine the infinite size transition temperature. The errors are given as the maximum of the statistical error of the fit and the deviation of the extrapolated transition temperature when the smallest size is not included in the fit. For $\nu=1/7$ the data does not appear to fit the scaling form which is expected as the prefactor of the $L^{-d}$ correction depends on the degeneracy of the ordered phase. For $\nu=1/7$ there are two chiral ground states. In chiral geometries used in the simulations, only one chirality is commensurate with the periodic boundaries and in achiral geometries, both chiralities are commensurate with the boundaries. We observe that the scaling regime fits reasonably well when we split the points into these two degeneracies.

\begin{figure*}
    \centering
    \includegraphics[width=0.5\linewidth]{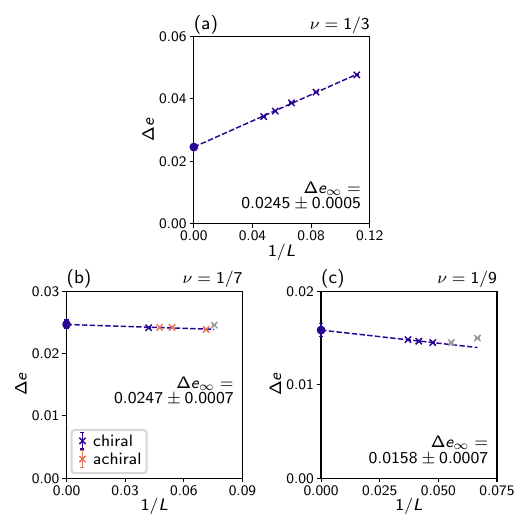}%
    \includegraphics[width=0.5\linewidth]{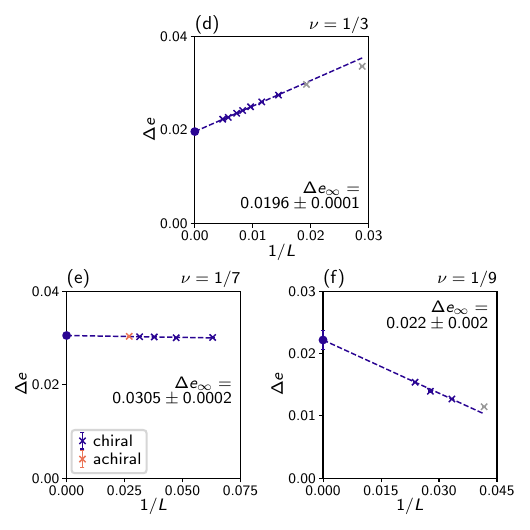}
    \caption{Finite size scaling of the latent heat $\Delta e=\langle e\rangle_{\rm dis.}-\langle e\rangle_{\rm ord.}$ at different filling fractions of the OCP in the background coming from chiral TBG (a)-(c) and the lattice Coulomb gas (d)-(f) at $\beta_{C_{\rm max}}$. A linear fit of the form $\Delta e=\Delta e_\infty-a/L$ is used to extrapolate to the latent heat in the thermodynamic limit where $L=\sqrt{N/\nu}$ is the linear size of the system. The greyed out points are not included in the fits.}
    \label{fig:delta_e}
\end{figure*}

From the histograms we observe that the energies corresponding to the peaks move slightly. Therefore, we compute the difference between the mean energy in each phase as an estimate of the latent heat
\begin{equation}
    \Delta e=\langle e\rangle_{\rm dis.}-\langle e\rangle_{\rm ord.}.
\end{equation}
The samples are assigned to each phase through an order parameter cut-off that is chosen as the position of the minimum between the peaks in the order parameter histogram at $\beta_{C_{\rm max}}$. The results are shown in Fig~\ref{fig:delta_e}. We observe that the continuous chiral TBG plasma at the fillings $\nu=1/7$ and $1/9$ and the lattice Coulomb gas at the filling $\nu=1/7$ are in a mostly stable regime with size independent latent heat. The other systems all approach a constant positive latent heat with increasing system size and the corrections appear to be proportional to $1/L$ for large system sizes which suggests that they come from the contribution of interfaces to these means. Using linear fits of $\Delta e$ versus $1/L$ we extract the infinite size latent heat. The errors are determined as for the extrapolated transition temperatures.

\begin{figure*}
    \centering
    \includegraphics[width=0.5\linewidth]{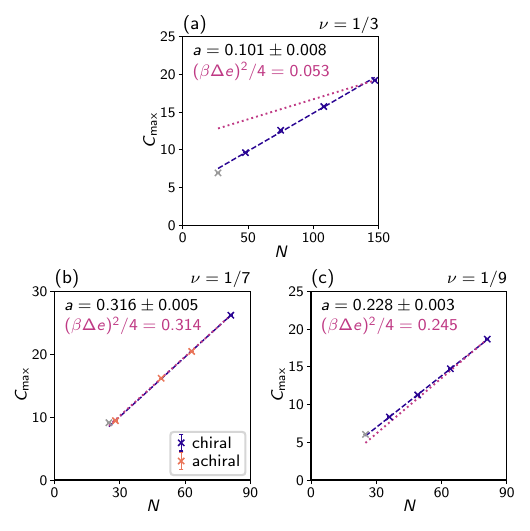}%
    \includegraphics[width=0.5\linewidth]{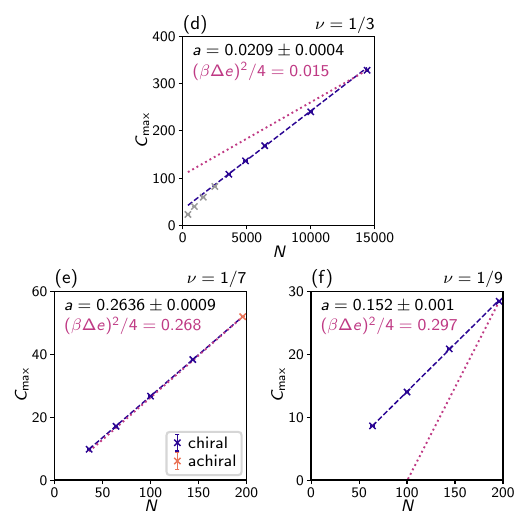}
    \caption{Finite size scaling of the maximum heat capacity at different filling fractions of the OCP in the background coming from chiral TBG (a)-(c) and the lattice Coulomb gas (d)-(f). A linear fit of the form $C_{\rm max}=aN+b$ is used to verify the scaling with $N$ and compare the slope to the prediction $(\beta_\infty\Delta e_\infty)^2/4$. The greyed out points are not included in the fits.}
    \label{fig:Cmax}
\end{figure*}

Another indicator of first order transitions is that the maximum specific heat scales with $L^d$.~\cite{LandauBinder} Moreover, the prefactor is fixed by the infinite size latent heat and transition temperature as
\begin{equation}\label{eq:cmax}
    C_{\rm max}=\frac{(\beta_c\Delta e)^2}{4}N+{\rm const}.
\end{equation}
In Fig~\ref{fig:Cmax} we observe the correct scaling for large system sizes, we extract the slope by a linear fit to Eq~\eqref{eq:cmax} and compare it with the prediction from the transition temperature and latent heat (in pink). The predictions fit reasonably well. The deviations in the $\nu=1/3$ systems and in the $\nu=1/9$ lattice Coulomb gas can be explained because the latent heat did not attain its asymptotic value in these systems at the considered sizes.

\begin{figure*}
    \centering
    \includegraphics{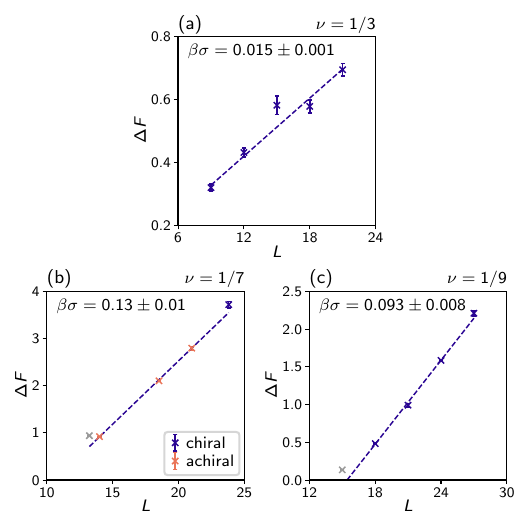}%
    \includegraphics{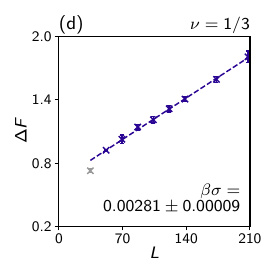}
    \caption{Finite size scaling of the interface free energy at different filling fractions of the OCP in the background coming from chiral TBG (a)-(c) and the lattice Coulomb gas (d). A linear fit of the form $\Delta F=2\beta\sigma L+b$ is used to verify the scaling with $L$ and extract the surface tension $\sigma$ of the interfaces from the slope. The greyed out points are not included in the fits.}
    \label{fig:delta_f}
\end{figure*}

Another property of first order transitions is the scaling of the bulk free energy barrier between the phases. Let $\beta_{\rm eq}$ be the temperature at which the peaks in the energy histogram have equal height $P_{\rm max}$ and let $P_{\rm min}$ be the height of the minimum of the histogram between the peaks. The bulk free energy barrier is then
\begin{equation}
    \Delta F=\ln \frac{P_{\rm max}}{P_{\rm min}}
\end{equation}
and scales as $\Delta F\sim L^{d-1}$.~\cite{LeeKosterlitz1991} The prefactor is given by $2\beta\sigma$ where $\sigma$ is the surface tension of the interfaces of the two coexisting phases. We determine $\beta_{\rm eq}$ again from histogram reweighting and the results are shown in Fig~\ref{fig:delta_f}. The scaling is confirmed by linear fits with errors reported as above. Within uncertainties the scaling works very well at larger system sizes. It is noteworthy that both $\nu=1/3$ systems, but especially the lattice Coulomb gas, have a very small surface tension. This highlights that these are weak first order transitions. The surface tension gives a scale of the interfaces as $L^*\sim1/(\beta\sigma)$. Below this scale, fluctuations between the phases have little free energy cost, above this scale interfaces become strongly suppressed. For $\nu=1/7$ and $1/9$ in the chiral TBG model the studied system sizes are several times larger than this length scale ($\nu=1/7:\ L^*=7.7\pm0.6$ and $\nu=1/9:\ L^*\approx10.8\pm0.9$). The transitions for both $\nu=1/3$ systems are weakly first order which results in a very large length scale of the interfaces (chiral TBG: $L^*=67\pm4$ and lattice Coulomb gas: $L^*=360\pm10$). The system sizes we study are significantly smaller than these length scales which means that corrections to the first order properties are expected. To resolve these length scales is outside of the scope of our analysis because the sizes we investigate already show the first order scaling.

We could not determine the bulk free energy barrier for the lattice Coulomb gas at fillings $\nu=1/7$ and $1/9$ as for these systems the energies of the ordered phase lie in a single energy bin for all bin sizes and therefore the peak height of the histogram is meaningless and $\beta_{\rm eq}$ is undefined. Moreover these systems feature an energy gap at energies above that of the ordered phase (as seen in Fig~\ref{fig:e_hist}) and therefore the histogram minimum between the peaks is zero and the bulk free energy barrier undefined as well.
\begin{figure}
    \centering
    \includegraphics[width=\linewidth]{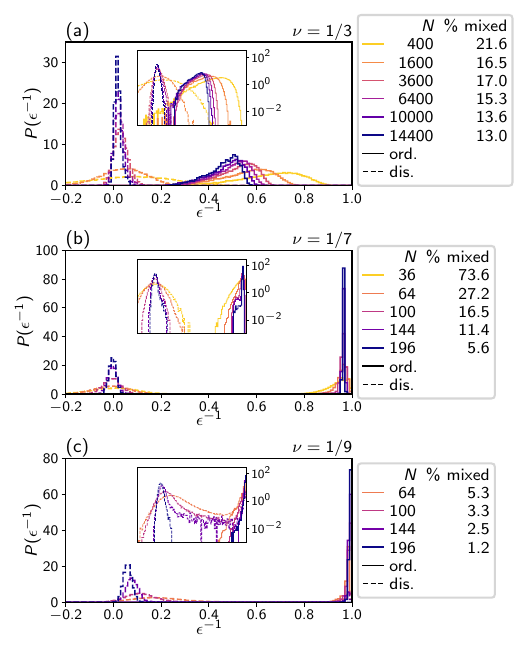}
    \caption{Histograms of the inverse dielectric constant depending on the phase of the lattice Coulomb gas for different filling fractions at $\beta_{C_{\rm max}}$. To obtain the histograms blocks of data are assigned to the either phase if at least 90\% of the data points in the block belong to that phase based on an order parameter cut-off. Mixed blocks that are not 90\% in one phase are not counted for the histograms and reported as the mixed block percentage for each size in the legend.}
    \label{fig:eps_inv_phase_hist}
\end{figure}

Finally, we argue that the transitions from the dielectric to the screening plasma are tied to the first order transitions and there are no separate charge unbinding transitions. We compute the histograms of the inverse dielectric constant $\epsilon^{-1}$ for the lattice Coulomb gas conditioned on each phase shown in Fig~\ref{fig:eps_inv_phase_hist}. For this we compute $\epsilon^{-1}$ over batches of samples longer than the integrated autocorrelation time and add them to either histogram if more than 90\% of the samples in the batch are in the corresponding phase (identified by a cut-off of the order parameter). Mixed batches are discarded. We observe that the distributions of the dielectric constant in the two phases are well separated with no overlap at larger system sizes and the distributions become sharper with larger systems. This indicates that $\epsilon^{-1}$ takes on distinct values in each bulk phase and the transition in $\epsilon^{-1}$ is simply governed by the first order transition observed in the energy histograms and the order parameter. This also concludes why there are no intermediate phases as there is only one first order phase transition between two bulk phases with different properties. 

\FloatBarrier

\bibliography{lib}

\end{document}